\documentclass[runningheads]{llncs}
\usepackage{graphicx}
\usepackage{url}
\usepackage{hyperref}
\usepackage{xcolor}

\usepackage{multirow}
\usepackage{booktabs}
\AtBeginDocument{%
  \providecommand\BibTeX{{%
    \normalfont B\kern-0.5em{\scshape i\kern-0.25em b}\kern-0.8em\TeX}}}

\graphicspath{{./images/}}

\begin{document}

\title{Towards Cutting Down on False Negatives with Agentic Threat Modeling}

\author{Gloria Isedu\inst{1} \and Alexander Serebrenik\inst{2} \and Katja Tuma\inst{3}}
\authorrunning{G. Isedu et al.}
\institute{
  Department of Computer Science, Eindhoven University of Technology, Eindhoven, The Netherlands \\
  \email{g.o.isedu@tue.nl} \and
  Department of Electrical Engineering, Eindhoven University of Technology, Eindhoven, The Netherlands \\
  \email{a.serebrenik@tue.nl} \and
  Department of Informatics, Eindhoven University of Technology, Eindhoven, The Netherlands \\
  \email{k.tuma@tue.nl}
}
\maketitle
\begin{abstract} 
\textbf{Context and motivation:} Security experts use threat modeling to manually identify software security threats and plan for appropriate countermeasures.
\textbf{Problem:} This is an effort-intensive process and leaves room for uncertainty about potential false negatives (threats that have gone unnoticed).
Large language models (LLMs) promise to help scale threat generation, but no existing work investigates to what extent LLM-as-a judge help unearthing false negatives.
\textbf{Ideas/Results:} Our goal is to design an empirical evaluation for comparing \emph{unique threats} generated by LLM-assisted threat modeling.
We found that LLMs can generate unique and valid threats, albeit one third were generic.
Compared to prompting one LLM, LLM-as-a-judge solution generated less threats with more verbose threat descriptions.
Finally, compared to manual assessment, none of the semantic-preserving distance models 
(BERT, AttackBERT, CySecBERT, SecureBERT)
could be used to detect equivalent and unique threats.
\textbf{Contribution:} We developed a qualitative guide for assessing threats, an evaluation of semantic distance models, and conducted a comparative evaluation of zero-shot LLM against zero-shot LLM-as-a-judge.
Our results are preliminary, but this work demonstrates added value for empirical researchers investigating reliability of using LLMs for security threat analysis.

\end{abstract}

\keywords{
Threat Modeling  \and Security requirements \and LLMs 
}
% \end{abstract}
%\ccsdesc[100]{LLMs for threat modelling~Security} 
% \ccsdesc[300]{Computing methodologies~agentic systems}

\section{Introduction}

Threat modeling is the de-facto method to identify security threats and derive security requirements early in software development.
Identifying security risk early-on can help avoid the high cost of vulnerabilities, which is becoming a core requirement for designing secure systems.
For example, the new International Standard for AI management systems (ISO/IEC 42001~\cite{ISO42001_2026}) lists threat modeling as a key requirement.
During threat modeling security and domain experts plan for security countermeasures (e.g., encryption of high-valued data flows) to mitigate the risk of identified threats. 
These outcomes are consumed by product owners for security requirement refinement and pentesters.
However, threat modeling relies on human brainstorming, %~\cite{messe2020asset}, 
which is prone to result in overlooked threats (false negatives) and does not scale~\cite{tuma2018Threat}.

To address this, research proposes to use LLMs for threat generation, including privacy threats~\cite{bissoli2026benchmarking}, attack trees~\cite{Gadyatskaya2023ChatGPT}, and threat intelligence extraction~\cite{alam2024ctibench,hmimou2025multi,hu2024llm}. While offering novel perspectives, LLMs also hallucinate and are unreliable when processing security threat information~\cite{Mezzi2025large}.
Evaluating agentic architectures at scale remains challenging: studies often rely on simplified cases~\cite{DBLP:conf/cscwd/WangHXWJCJ22} rather than real-world reports~\cite{cisa2020solarwinds} as manual assessment is costly.
% ~\cite{sallou2024breaking}. 
On the other hand, large-scale evaluations use similarity metrics or (yet another) pre-trained language model (e.g., SecureBERT%~\cite{aghaei2022securebert}
), without manual checks~\cite{bissoli2026benchmarking}.

\textbf{Novelty.} This work envisions evaluating overlooked threats when using agentic architectures for threat modeling. We are the first to (i) assess to what extent LLM-as-a-judge reduces false negatives compared to a single LLM and (ii) evaluate using pre-trained models to assess LLM-generated threats.

We are first interested to evaluate whether LLMs can generate threats that have been overlooked by analysts. To this aim we use an openly available ground truth and pose the first research question.  
\textbf{RQ1: Can LLMs generate valid threats overlooked by analysts?} 

Widyasari et al.~\cite{widyasari2025let} show that LLM-as-a-judge architectures outperform single LLMs for vulnerability detection. 
% However whether this advantage extends to threat generation remains unexplored. 
% Inspired by their approach, 
Similarly, we investigate LLM-as-a-judge against a single LLMs as a starting point.
But our vision for scaling the evaluation of generated threats is to automatically filter out equivalent threats, allowing analysts to focus on manually verifying the smaller subset of unique threats that define model superiority. Thus we pose the second research question:
\textbf{RQ2: Does LLM-as-a-judge outperform single LLMs in generating threats?}

Standard metrics like BLEU and ROUGE rely on syntactic n-gram overlap, failing to capture semantic nuances in cybersecurity discourse (e.g., distinguishing `malware' from `ransomware'). %~\cite{basel2023attackbert}. 
Therefore, related work employs domain-adapted embedding models for threat comparison. %~\cite{aghaei2022securebert,bayer2024cysecbert}. 
However, evaluating threat feasibility, specificity, and equivalence requires deep domain expertise~\cite{mbaka2026less} and without complete manual verification, which challenges scalability, large-scale benchmarks cannot reliably reflect the true practical utility of LLMs.
This leads us to investigate the third research question.

\textbf{RQ3: Can pre-trained models effectively assess generated threats?}

We contribute (i) guidelines for assessing threat validity and uniqueness, (ii) an evaluation of semantic distance models (BERT, AttackBERT, CySecBERT, SecureBERT) for detecting unique threats, and (iii) a comparison of zero-shot LLM and LLM-as-a-judge against an open ground truth.
Both approaches generated valid, unique threats, although one-third were generic. LLM-as-a-judge produced fewer, more verbose threats and none of the semantic distance models reliably distinguished equivalent from unique threats. Finally, our preliminary findings favour single-agent LLMs.

 \section{Related work}
 \label{sec:related-work}

\subsection{Generation and processing of security threats with LLMs}

\textbf{Threat modeling.}
While automated threat modeling traditionally relies on knowledge bases and formal graphical models~\cite{tuma2018Threat}, fewer studies examine GenAI-based automation~\cite{bissoli2026benchmarking,Gadyatskaya2023ChatGPT}. 
Bissoli et al.~\cite{bissoli2026benchmarking} compared single-agent LLMs and agentic LLM-as-a-judge pipelines for privacy threat modeling; however, their evaluation relied on LLM-generated benchmarks without manual quality verification. 
Similarly, Gadyatskaya and Papuc~\cite{Gadyatskaya2023ChatGPT} showed that LLMs generate relevant attack trees but lack high-level logical reasoning for complex scenarios. 
Whether these observations generalize to natural language threat elicitation validated against human ground truth remains an open question.

% CTI
\textbf{Cyber threat intelligence.} 
In cyber threat intelligence (CTI), Alam et al.~\cite{alam2024ctibench} introduced a practical benchmark evaluating LLM reasoning and comprehension. 
Other works apply LLMs to specific text processing tasks, such as incident report summarization~\cite{kramer2025integrating} and runtime threat detection using multi-agent architectures~\cite{hmimou2025multi}. 
% Similarly, Hu et al.~\cite{hu2024llm} focus on automated knowledge graph construction from threat intelligence. 
Unlike these approaches, which center on parsing existing data or runtime logs, our work leverages LLMs' deductive capabilities during the software design phase to elicit design-time threats and address overlooked risks (false negatives).

\vspace{0.7\baselineskip}
\noindent
\fbox{\begin{minipage}{0.96\columnwidth}
\textbf{Research gap: } 
Related work in threat modeling and cyber threat intelligence has been focused on evaluating LLMs in isolation and for false positives. This work is the first to investigate how much LLM-as-a-judge can help reduce false negatives when compared to single LLM.

\end{minipage}}

\subsection{Evaluations and metrics for LLMs in software engineering}

\textbf{Metrics.} Natural language processing relies on %
BLEU%~\cite{papineni2002bleu} 
and ROUGE %~\cite{lin2004rouge} 
for lexical overlap metrics. 
However, these metrics often fail to capture semantic nuances  
and do not work well for security context~\cite{alam2024ctibench,hu2024llm}.
As opposed to BLEU and ROUGE, AttackBERT, %~\cite{basel2023attackbert}, 
CySecBERT%~\cite{bayer2024cysecbert} 
and SecureBERT%~\cite{aghaei2022securebert} 
are fine-tuned for security context.
%AttackBERT maps descriptions into a tactical vector space, ensuring evaluation scores reflect more than just linguistic similarity.
SecBERT and CySecBERT are domain specific models that reportedly outperform ROUGE, BLEU, and standard BERT.%~\cite{aghaei2022securebert,bayer2024cysecbert}.
% as they use security-aware contextual embeddings to recognize semantic equivalence between technically synonymous terms

\vspace{0.7\baselineskip}
\noindent
\fbox{\begin{minipage}{0.96\columnwidth}
\textbf{Research gap: } 

Security fine-tuned BERT models are effective for specialised security NLP tasks%~\cite{bayer2024cysecbert}
, but their reliability in comparing generated threats remains unexplored. This work is the first to critically inspect the use of pre-trained models to scale up assessments of LLM generated security threats.
\end{minipage}}

\section{Methodology}
\label{sec:methodology}
% -----------------------CUT REFERENCES--------------------------
% Following Stol and Fitzgerald~\cite{DBLP:journals/tosem/StolF18}, we conduct a mixed-methods lab experiment.
% We introduce the scenarios and ground truth threat analysis from~\cite{mbaka2026less}, followed by the LLM-as-a-judge and single-LLM setups and  evaluation criteria.

According to Stol and Fitzgerald~\cite{DBLP:journals/tosem/StolF18} our work is a laboratory experiment.
In what follows we present the adopted mixed methods approach. First, we present the scenarios and the ground truth threat analysis available from~\cite{mbaka2026less} which is used for result analysis. 
Second, we present the implementation of the LLM-as-a-judge and single LLM setup and continue to present the qualitative criteria for assessing generated threats.

\subsection{GitHub and Kubernetes scenarios}
Due to a scarcity of verified public threat analyses~\cite{tuma2018Threat}, we evaluate our approach on two scenarios with available ground-truth data: updating a GitHub (GH) repository and deploying a Kubernetes (K8) pod~\cite{mbaka2026less}. 
These systems were chosen because they offer high industrial relevance, extensive public threat knowledge~\cite{mitre_attck_2020}, multi-component interaction, and full reproducibility. 
%
%We utilize human STRIDE threat modeling reports established by Mbaka and Tuma~\cite{mbaka2026less}. 
%The resulting ground truth contains 10 threats for GitHub and 11 for Kubernetes, with each entry detailing a description, assumptions, STRIDE category, and affected component.
Table~\ref{tab:ground-truth-k8} shows the ground truth threats for the Kubernetes scenario.

% % \as{This subsection is part of the methodology and not of the results}

\begin{table}[tb]
    \centering
 \caption{Ground truth threat descriptions for the Kubernetes scenario. 
 %For brevity we only show threat descriptions. 
 Depending on the assumptions these threats can be valid or not.}
    \label{tab:ground-truth-k8}
    \scriptsize{
    \begin{tabular}{
    p{0.05\columnwidth} 
   p{0.95\columnwidth}
 @{}p{\dimexpr\columnwidth-2\tabcolsep\relax}@{}
    l
    }
        ID & Threat Description \\
         \toprule
$1$ &	
Exploit a vulnerability in an Internet-facing web app to get a reverse shell on a pod. \\
\hline
$2$	& 
An attacker uses leaked (e.g. on Github) cluster configuration file (e.g. /...admin.conf) to interact with the cluster, potentially jeopardize running workloads and creating malicious pods. \\
\hline
$3$ &
Spoofing a cluster admin by stealing the authentication credentials via a social engineering. \\
\hline
$4$	& 
An attacker with shell access to only one pod which has no resource limits applied can crash the worker node on which that pod is running, causing a Denial of Service. \\
\hline
$5$	&
An attacker able to upload images to a container registry from which a Kubernetes cluster retrieves pods images, he or she can potentially execute a malicious pod inside the cluster and get a shell from the malicious container. \\
\hline
$6$	& 
Privileged containers run as root on the host, thus an attacker compromising one of such containers, gets automatically root access on the host. \\
\hline
$7$	& 
If a malicious pod is deployed into a namespace of the cluster with network policies in place, the attacker can use such a pod to send bogus network packages to pods in different namespaces to jam the exposed ports, causing a disruption in the cluster performance. \\
\hline
$8$ &
If a developer embeds a secret in a Dockerfile A, then builds an image (A), an attacker with access to image A can reverse the image’s layers to not only observe the embedded secret in Dockerfile A but also from other images that were built from different Dockerfiles. \\
\hline
$9$ &
If an attacker compromises a running container, he/she can only continue exploiting the container by running the software already specified in Dockerfile with malicious inputs. \\
\hline
$10$ & 
An unauthenticated, non privileged attacker can upload custom pod configuration into the cluster to prepare for another attack, e.g. turning off logging service or cause a DoS. \\
\hline
$11$ & 
If an attacker compromises a pod in a cluster using a Layer 3 network solution, he/she can steal other pod's identities and laterally move within the cluster using the network bridge. \\
         \bottomrule
    \end{tabular}
    }
\end{table}

\subsection{Approach implementation} 
\label{subsubsec:analyze_gen_rep} 
% \commentGI{TODO: cut this in half}
We compare a single LLM with an agentic LLM-as-a-judge pipeline implemented in Python via the Gemini API. 
While single LLMs generate threat reports directly, our four-agent architecture decomposes the task following Mbaka et al.~\cite{mbaka2026less}: 
(i) a threat description agent, (ii) a STRIDE classification agent, (iii) an assumption analyst agent, and (iv) a judge agent that orchestrates revisions and iterative checks. 
This task decomposition mitigates long-context limitations~\cite{liu2024lost,hu2023large}.

Both approaches use zero-shot prompting, avoiding the performance drops associated with few-shot or fine-tuning in security tasks~\cite{Mezzi2025large}. 
Following empirical guidelines~\cite{baltes2026guidelinesempiricalstudiessoftware} we evaluate whether domain adaptation improves threat matching without labelled training data.
We assess semantic similarity using cosine distance across four embedding models: general-purpose BERT, cybersecurity-adapted SecureBERT, %~\cite{aghaei2022securebert}
and CySecBERT, %~\cite{bayer2024cysecbert}, 
and attack-specific AttackBERT. %~\cite{basel2023attackbert}. 

\subsection{Qualitative assessment of unique threats}\label{sec:qual_analysis}
\begin{table}[]
    \centering
    \scriptsize{
    \begin{tabular}{ p{0.2\columnwidth} p{0.7\columnwidth} 
    % p{0.3\columnwidth}
    } 
         \toprule
         Criterion & Description 
         % & Possible values  
         \\
         % possible values are alwasy the same (binary), waste of space in the table.
         \midrule
         % C1: Ground truth match index & Index of equivalent threat in human threat modelling report  & None/Index number(1-10) \commentKT{This is not a criterion this is just the index of equivalent threat. remove this row and just explain in the table caption when a threat is equivalent and when a threat is unique with respect to the criteria.} \\
         C1: Specificity & %\commentGI{TODO: rewrite this}
         A threat is not specific if the description is a logical disjunction of multiple generic attack scenarios. %This criterion evaluates how specific a threat description it details what the attacker has to have for the threat to happen and the object they attack e.g."A malicious actor with network access to the API server spoofs a legitimate kubectl client or user to execute unauthorized commands.". %\commentKT{double negation and use of another criterion - they should be independent. incomprehensible. Revise}
         % -> \commentGI{now?}
         % \commentKT{no, you still don't explain how you evaluate specificity, is it that it mentions particular versions or software, particular protocols, particular vulnerabilities? What makes it specific?}
         %\commentGI{how about now? i'm not sure the explanation was good so I also gave an example but that might be too much for the table}
         % & Yes/No 
         \\
         C2: Asset & The compromised software, information, firmware and/or hardware considered of value to the organisation is the same in both threats. %This describes if the entity (which is the asset in this case e.g. kubectl client) that the owner of the set of software, firmware and/or hardware presumably places value on in one threat is the same entity being referred to in another threat. %\commentKT{Incomprehensible, what entity, what owner? are you copy-pasting sentences from common criteria?} \commentGI{No, but I am using their lingo since I will cite them as definitions. In this case, the entity is the asset. I can't describe this asset saying "this is the asset that"}\commentKT{then explain what their lingo means. Reader that reads your paper might not know CC by heart.}
         % \commentGI{Does it read better?}
         
         % \commentGI{Gotten from https://www.commoncriteriaportal.org/files/ccfiles/CC2022PART1R1.pdf }
         % & Yes/No/N/A 
         \\
         C3: Threat scenario & 
         % This describes if the same structured description of how potential threat agents might exploit vulnerabilities to compromise an IT product's assets in both generated and human threats from the threat modeling report.
         % All that you wrote above is essentially this:
         The generated threat scenario describes the same attack steps.
         % & Yes/No/N/A 
         \\
         C4: Component & The same hardware, software, firmware components or modules are affected.
         % compromised by the vulnerability that invalidates the product's evaluated configuration. <-- suddenly you talk about vuls and configurations? Why? What if the threat is social engineering? then you can not use this criterion... 
        % by the threat.
         % & Yes/No/N/A 
         \\
         C5: Validity & (a) evidence in the documentation that the asset being compromised is exposed to this particular threat, or (b) reports of attack campaigns for this particular threat.
         %Evaluates whether there is evidence of the tool being used to implement the threat having the capability to implement the threat as described according to the documentation of the system under analysis or existing reports of attack campaigns %commentKT{evidence of what precisely?}  %\commentKT{wdym, existing reports of attack campaigns? reports of similar attacks exploiting the same vulnerability? what?} 
         %\commentKT{what does "there is evidence" of threat mean? documentation of what? It reads like only threats that have actually been realized and you can find mention of them in "some" documentation? Too vague} \commentKT{It is not concrete enough. I added more comments}
         % \commentGI{now?}
         % & Yes/No 
         \\
         \bottomrule
    \end{tabular}
    }
    \caption{Criteria for qualitative assessment of equivalent and unique threats.
   % For each generated threat, if C2-C4 are satisfied for exactly one threat from the ground truth, then this threat is marked as equivalent. If none of C2-C4 are satisfied for a generated threat, but C5 is satisfied, then the threat is marked as only unique. If none of C2-C4 are satisfied for a generated threat, yet C1 and C5 is satisfied, then this threat is marked as unique and valid. %\commentKT{Then what is the purpose of C1, it can be removed and it will have no impact on your analysis...?}
    % Uniqueness means that if there is a ground truth match index and C2 and C6 are both ’Yes’, then threat is unique 
    % \commentKT{This does not make sense C6 is no longer there, you mean equivalent? What about C1, C4, C5? please revise. I prepared the text for you above, just fill it in.}
    % \commentGI{I put ground truth and unique in the caption as requested here, let me know if this is what you meant or not} 
    %\commentKT{You had Latex errors from missing package inclusion and this table was not readable. I fixed the missing package for you and specified appropriate table cell types, but this type of sloppy work is not readable nor understandable and can not be submitted. The table needs work.}}
    % {TODO: criteria for qualitative assessment. Here also put the rules: If C1 and C2 are both true then, threat is unique....If at least C5 and C7 are true then threat is specific/valid...etc
    }
    \label{tab:qual_metric}
\end{table}
% 
%} 
%~\cite{labunets2017experiment} <--this is workshop paper. Either cite their conference / journal paper or not at all.
Threat modelling outcome quality is ill-defined and subjective~\cite{tuma2018Threat}. 
Table \ref{tab:qual_metric} shows our qualitative assessment criteria loosely based on the Common Criteria~\cite{CommonCriteria2022Part1}.
For each generated threat, if C2-C4 are satisfied for exactly one threat from the ground truth, then this threat is marked as equivalent. If none of C2-C4 are satisfied for a generated threat, but C5 is satisfied, then the threat is marked as only unique. If none of C2-C4 are satisfied for a generated threat, yet C1 and C5 is satisfied, then this threat is marked as unique and valid.

\section{Preliminary results}
\label{sec:results}

\subsection{RQ1: Can LLMs generate valid overlooked threats?} 
\label{subsec: qualitative_analysis}
% \subsection{Qualitative analysis of uniqueness and validity}

% % new table design
\begin{table}[t]
    \centering
    %\resizebox{\columnwidth}{!}{%
    \scriptsize{
    \begin{tabular}{l l l c | l c}
        \toprule
        Setup & Gen. & Equiv. & (S,V,B) & Unique & (S,V,B) \\
        \midrule
        K8 single agent & 15 & 7 & (5, 7, 4) & 8 & (6, 8, 6) \\
        K8 LLM-as-a-Judge  & 8  & 6 & (5, 6, 5) & 2 & (2, 2, 2) \\
        GH single agent & 12 & 4 & (4, 4, 4) & 8 & (6, 6, 5) \\
        GH LLM-as-a-Judge  & 8  & 4 & (3, 4, 3) & 4 & (3, 4, 3) \\
        \bottomrule
    \end{tabular}
    }
  %  }
    \caption{Assessment of threats.   \textit{Equiv.} stands for Equivalent, \textit{S,V,B} for Specific, Valid and Both specific and valid. 
    % ----------------cut for paper limit ---------------------
    % Zero-shot prompts did not specify the number of generated threats.
    % \commentKT{TABLE OVERFLOWS MARGINS!}
    }
    \label{table: valid-specific}
\end{table}

We adopted the assessment criteria from Section \ref{sec:qual_analysis} to determine whether LLMs generated unique threats.
Table \ref{table: valid-specific} summarizes equivalent and unique threats among the generated threats. 
Over half of the generated threats were assessed as unique both for Kubernetes and for GitHub, and both for a single-agent LLM and LLM-as-a-Judge.
While most threats were valid, some were not specific enough.
Zooming into the unique threats, almost one third (7/24) were too general which would not be helpful to security analysts in improving their analysis outcomes. 
% 
% \commentGI{I gave an example of the non valid above now}\commentKT{nice}
% new -valid not specific
% --------------------------------cutout 2 ----------------------------
% \changes{An example of a threat that fulfils uniqueness, validity but not specificity is the following:
% 
% [\textsc{Threat 5 (generated)}]: \textit{``An unauthorized actor tampers with pod configurations, network policies, or secrets stored in the etcd database, bypassing API Server validation.\dots''}
% 
% % \commentKT{there is an error here, I commented the problematic code.}\commentGI{TODO: debug} - Fixed it
% % Validity justification: \textit{``An attacker with direct access to this API may be able to bypass controls that detect or prevent certain actions as stated in 
% % \href{https://kubernetes.io/docs/concepts/security/api-server-bypass-risks/\#:~:text=Direct\%20access\%20to\%20the\%20kubelet,detect\%20or\%20prevent\%20certain\%20actions}{Kubernetes documentation}''}
% 
% Threat 5 is unique since it had no equivalent match in the ground truth (C2-C4), but it is not specific as describes a logical disjunction of attack scenarios (C1).
% % (pod configurations, network policies and stored secrets in etcd database can be tampered with but are all different attack scenarios).
% According to Kubernetes documentation ``An attacker with direct access to this API may be able to bypass controls that detect or prevent certain actions''.
% Thus, Threat 5 is valid as documentation shows that the asset (API Server validation) is exposed to the threat.}
% --------------------------------cutout 2 end ----------------------------
% 
Only two of the unique threats are not valid:  the first was invalid as it directly contradicted the documentation of the system and the other was invalid as it was too general and had no proof in documentation to support it.

\vspace{0.7\baselineskip}
\noindent
\fbox{\begin{minipage}{0.96\columnwidth}
\textbf{Answer to RQ1: } Both single-agent and agentic solutions generated unique and valid threats (20 in total) that were overlooked. However, almost one third of the unique threats were not specific enough.
% (7 in total) and therefore invalid regardless of proof in documentation invalid (), ....
This indicates that generated threats should still be carefully checked, potentially demanding a lot of manual effort. 
Focusing that effort only on comparing the different threats could be one way to scale the evaluation.
\end{minipage}} 

\subsection{RQ2: Does LLM-as-a-judge outperform single LLMs?}
% \subsection{Quantitative analysis of semantic-preserving distance models}
% \as{Again, please repeat the RQ.}
For each pair of threats \textit{(generated, ground truth)} we computed the similarity scores with four transformer-based embedding models.
% (BERT, AttackBERT, CySecBERT and SecureBERT).
We then compared the most similar pairs with our identified equivalent threats.
% \textbf{RQ2: Do multiple agents outperform a single agent in finding overlooked threats?}
% \commentKT{add example pairs: single vs agentic threats that show they are omre verbose}
% \commentGI{TODO: conclude that agentic generates less threats and descriptions are more verbose}
We found that the threat descriptions generated by the agentic LLM were more verbose than those generated by the single-agent LLM. 
% --------------------------------cutout 4 ----------------------------
% \changes{Consider the following examples.
%
% % Single-agent LLM generated threat: 
%
% [\textsc{Single}]: 
% \textit{``A vulnerability in the API Server is exploited to bypass existing authorization checks and gain cluster-wide administrative privileges.''}  
%
% % Agentic LLM-generated threat:
% [\textsc{LLM-as-a-Judge}]:
% \textit{``An attacker gains unauthorized access to the API Server or exploits a vulnerability in its authentication/authorization mechanism (e.g., weak credentials, compromised kubectl client, or API Server vulnerability). With elevated privileges, the attacker can create, modify, or delete cluster resources, deploy malicious Pods, exfiltrate sensitive data, or even install compromised controllers, leading to complete cluster compromise and data breaches''.} 
% }
% --------------------------------cutout 4 end ----------------------------
This turned out to be a pattern: the agentic LLM's threat descriptions were more verbose compared to those of the single LLM.
% \as{Can we support this conclusion by statistical testing (compare the number of sentences/words?!}
% \commentKT{Good idea, Gloria can you run a statistical test? TODO}
The number of characters generated by LLM-as-a-judge is significantly greater across all prompts (Mann-Whitney $U$ test, $p < 0.001$).
%than the number of words generated by single LLM.
% The number of characters generated by LLM-as-a-judge is significantly greater across all prompts (Welch's $t$-test, $t = 22.25, p = 4.08 \times 10^{-6}$) than the number of words generated by single LLM.

% significantly increased the descriptive detail of the outputs compared to the single-LLM baseline, as verified by both a Welch’s $t$-test ($t = 22.25, p = 4.08 \times 10^{-6}$) and a Mann-Whitney $U$ test ($U = 120.00, p < 0.001$)

% % gt_match
% Exploit a vulnerability in an Internet-facing web application to get a reverse shell on a pod.
\vspace{0.7\baselineskip}
\noindent
\fbox{\begin{minipage}{0.96\columnwidth}
\textbf{Answer to RQ2: } 
Compared to a single-agent LLM, LLM-as-a-judge generates fewer unique threats with more verbose threat descriptions. 
Based on the preliminary study, the single-agent LLM should be a preferred to assist the security analyst in finding overlooked threats. %\commentGI{I don't think this is a "strong" conclusion as the reviewer said given the data we have to be honest. It is an appropriate conclusion, it's not an exageration.}
\end{minipage}}

\subsection{RQ3: Can pre-trained models effectively assess generated threats?}
% \textbf{RQ3: Can BERT variations be effectively used to compare generated security threats?}
%%%%%%%%%%%%%%%%%
% To evaluate the semantic equivalence between agent generated threat modelling reports \commentKT{not reports, you mean threats? review globally the terminology} and the human threat modelling reports \commentKT{are you talking about the ground truth for K8 and Github?},  
% \commentKT{Given the manually assessed threats from \ref{}} 
% This analysis aims to 
% we can determine which model most reliably detects equivalent and unique threats.
% identifies equivalence in a security context, moving beyond the limitations of lexical overlap.
We evaluated threat-pair similarity (\textit{generated, ground truth}) across four embedding models. 
Mean scores varied considerably (BERT: 0.60, AttackBERT: 0.30–0.40, CySecBERT: 0.70–0.80, SecureBERT: 0.90), but standard deviations remained small ($\sigma \le 0.17$). 
Analyzing the Coefficient of Variation 
%($CV = \frac{\sigma}{\mu}$) 
revealed low variability for CySecBERT ($CV=0.04$) and SecureBERT ($CV=0.02$), moderate for BERT ($CV=0.10$), and high for AttackBERT ($CV=0.35$). 
This low score spread—particularly for CySecBERT and SecureBERT—indicates poor discriminating power for classifying threat equivalence.
%(detailed tables are in our replication package~\cite{anonymous2026zenodo}).
% 
Comparing high-scoring pairs to manual ground truth (Table~\ref{table: bert_agree_w_gt}), no model consistently identified the correct equivalent pair at top-1 (BERT: 25–33\%, AttackBERT: 13–42\%, CySecBERT: 13–25\%, SecureBERT: 13–25\%). 
Expanding the window to top-3 improved performance, most notably for AttackBERT on agentic threats (63\%), yet model consistency remained poor.

\begin{table}[]
\begin{center}
\caption{Model agreement with manually identified equivalent threats, and $\uparrow$ for improvement in terms of proportion of new correct pairs to all correct pairs. 
% \as{What is the meaning of $\uparrow$?}
% \commentKT{After fixing the mistakes in your table and adding also the Total improvements sth interesting emerges: threats generated by multi agent are still more distinguishable (top 3) compared to threats generated by single!}
}
    \label{table: bert_agree_w_gt}
\scriptsize{
\begin{tabular}{ l l l l l} 
    \toprule
    Model and scenario & \multicolumn{2}{l}{Correct pairs} & \multicolumn{2}{l}{Correct pairs (among top 3) } \\
    \midrule
      & Single & Judge & Single ($\uparrow$) & Judge ($\uparrow$) \\
    \midrule
    BERT K8 & 2/7 & 1/6 &  3/7 (14\%) & 1/6 (0\%) \\
    BERT GH & 2/5  & 1/4 & 2/5 (0\%) & 2/4 (25\%) \\ 
    \cline{2-5}
    Total & 4/12 & 2/8 & 5/12 (\textbf{8\%}) & 3/8 (\textbf{13\%}) \\ 
    \midrule
    AttackBERT K8 &  4/7 &  0/6 &  4/7 (0\%) &  4/6 (100\%) \\
    AttackBERT GH & 1/5  & 1/4 & 1/5 (0\%) & 2/4 (25\%) \\ 
    \cline{2-5}
    Total & 5/12 & 1/8 & 5/12 (\textbf{0\%}) & 6/8 (\textbf{63\%}) \\ 
    \midrule
    CySecBERT K8 &  3/7 &  0/6 &  5/7 (29\%) &  0/6 (0\%) \\
    CySecBERT GH & 0/5  & 1/4 & 2/5 (40\%) & 3/4 (50\%) \\ 
    \cline{2-5}
    Total & 3/12 & 1/8 & 7/12 (\textbf{33\%}) & 3/8 (\textbf{25\%})\\ 
    \midrule
    SecureBERT K8 &  2/7 &  0/6 &  2/7 (0\%) &  2/6 (50\%) \\
    SecureBERT GH & 1/5  & 1/4 & 2/5 (20\%) & 2/4 (25\%) \\ 
    \cline{2-5}
    Total & 3/12 & 1/8 & 4/12 (\textbf{8\%}) & 4/8 (\textbf{38\%}) \\ 
    % \midrule
    \bottomrule
\end{tabular}
}
\end{center}
\end{table}

\vspace{0.7\baselineskip}
\noindent
\fbox{\begin{minipage}{0.96\columnwidth}
\textbf{Answer to RQ3: } Neither baseline BERT nor fine-tuned models can be used to effectively detect equivalent and unique threats. While AttackBERT is most in line with our manual assessments, finding the correct equivalent threats is still worse than a coin-toss (5/12 or lower, in the best case 6/8).
\end{minipage}}

\section{Conclusion and future work}
\label{sec:conclusion}
% \commentKT{Begin with a brief account of threats to validity and how we mitigated those: subjective bias in qualitative analysis, models potentially having access to GT as it is open access, ...
% Then discuss implication of main preliminary finding
% Finish with a paragraph on how we take this to scale on GitHub projects.
% }
% - subjective
% -data leak
% - 
We designed an empirical evaluation for finding overlooked threats with LLM-assisted threat modeling. As a first step, we evaluated zero-shot LLMs against LLM-as-a-judge for threat modeling using an open ground truth. While LLM-as-a-judge produced fewer, more verbose descriptions, both setups generated unique threats, a third of which were generic. 
Notably, semantic-preserving distance models failed to detect equivalent and unique threats compared to manual assessment, highlighting the nuanced nature of security evaluations.

To mitigate subjective bias, independent reviews by the last author resolved assessment disagreements (14/43). 
Potential training-data contamination was addressed by pre-training date verification,
% ~\cite{zhu2025establishing}, 
where we ensured the model used was pre-trained before the ground truth publication date (April 30, 2025). Although a single-model scope (Gemini) without multi-run convergence checks due to resource constraints, and execution variability remain limitations that would be further explored. %as variables in our future work.
Future work will explore few-shot prompting, multi-run convergence, scaling to open-source GitHub projects, and adopting human-validated qualitative assessment frameworks~\cite{hamer2025closing} alongside statistical sample sizing (e.g., Agresti-Coull-Wilson).

\section*{Data Availability Statement}
\label{sec:das}
% \commentKT{MANDATORY FOR YOUR TYPE OF SUBMISSION! (eg full disclosure)}
% \commentGI{change text TODO}
\textit{Full disclosure, qualitative study.} The fully reproducible package supporting this study includes the LLM outputs, qualitative analysis files (including examples of unique, valid, equivalent threats), processing scripts for computing result tables, and is openly available on \url{https://zenodo.org/records/24167781} under a CC-BY 4.0 license.
% Creative Commons Attribution 4.0 International license
 
%The replication package contains all materials necessary to reproduce our findings.

% \commentKT{reference issues: -the way you name venues is inconsistent, eg "In international conference on security and privacy in communication systems" ([1]) vs "In Proceedings of the 38th International Conference on Neural Information Processing systems, NIPS '24...". Export all your BIBTEX citations from DBLP, it tends to be more consistent by default (compared to Scholar) and then verify manually.}
% \commentGI{TODO}
% \bibliographystyle{ACM-Reference-Format}
% \bibliographystyle{plainurl}% the mandatory bibstyle
\bibliographystyle{splncs04}
\bibliography{references.bib}

@article{widyasari2025let,
  author       = {Ratnadira Widyasari and
                  Martin Weyssow and
                  Ivana Clairine Irsan and
                  Han Wei Ang and
                  Frank Liauw and
                  Eng Lieh Ouh and
                  Lwin Khin Shar and
                  Hong Jin Kang and
                  David Lo},
  title        = {Let the Trial Begin: {A} Mock-Court Approach to Vulnerability Detection
                  using LLM-Based Agents},
  journal      = {CoRR},
  volume       = {abs/2505.10961},
  year         = {2025},
  //url          = {https://doi.org/10.48550/arXiv.2505.10961},
  //doi          = {10.48550/ARXIV.2505.10961},
  eprinttype   = {arXiv},
  eprint       = {2505.10961},
  timestamp    = {Mon, 23 Jun 2025 11:00:50 +0200},
  biburl       = {https://dblp.org/rec/journals/corr/abs-2505-10961.bib},
  bibsource    = {dblp computer science bibliography, https://dblp.org}
}

@inproceedings{hu2023large,
  author       = {Sihao Hu and
                  Tiansheng Huang and
                  Fatih Ilhan and
                  Selim Furkan Tekin and
                  Ling Liu},
  title        = {Large Language Model-Powered Smart Contract Vulnerability Detection:
                  New Perspectives},
  booktitle    = {TPS-ISA},
  pages        = {297--306},
  publisher    = {{IEEE}},
  year         = {2023},
  //url          = {https://doi.org/10.1109/TPS-ISA58951.2023.00044},
  //doi          = {10.1109/TPS-ISA58951.2023.00044},
  timestamp    = {Sun, 06 Oct 2024 21:15:35 +0200},
  biburl       = {https://dblp.org/rec/conf/tpsisa/HuHIT023.bib},
  bibsource    = {dblp computer science bibliography, https://dblp.org}
}

@inproceedings{Mezzi2025large,
  author       = {Emanuele Mezzi and
                  Fabio Massacci and
                  Katja Tuma},
  //editor       = {Mila Dalla Preda and
                  Sebastian Schrittwieser and
                  Vincent Naessens and
                  Bjorn De Sutter},
  title        = {Large Language Models Are Unreliable for Cyber Threat Intelligence},
  booktitle    = {ARES},
  series       = {LNCS},
  pages        = {343--364},
  publisher    = {Springer},
  year         = {2025},
  //url          = {https://doi.org/10.1007/978-3-032-00627-1\_17},
  //doi          = {10.1007/978-3-032-00627-1\_17},
  timestamp    = {Thu, 11 Sep 2025 20:25:44 +0200},
  biburl       = {https://dblp.org/rec/conf/IEEEares/MezziMT25.bib},
  bibsource    = {dblp computer science bibliography, https://dblp.org}
}

@article{mbaka2026less,
  author       = {Winnie Bahati Mbaka and
                  Katja Tuma},
  title        = {Less is more: usefulness of data flow diagrams and large language
                  models for security threat validation},
  journal      = {Empir. Softw. Eng.},
  volume       = {31},
  number       = {5},
  pages        = {122},
  year         = {2026},
  //url          = {https://doi.org/10.1007/s10664-026-10837-z},
  //doi          = {10.1007/S10664-026-10837-Z},
  timestamp    = {Wed, 20 May 2026 08:32:25 +0200},
  biburl       = {https://dblp.org/rec/journals/ese/MbakaT26.bib},
  bibsource    = {dblp computer science bibliography, https://dblp.org}
}

@InProceedings{Gadyatskaya2023ChatGPT,
  author    = {Gadyatskaya, Olga and Papuc, Dalia},
  booktitle = {Data Science and Artificial Intelligence},
  title     = {{ChatGPT Knows Your Attacks: Synthesizing Attack Trees Using LLMs}},
  year      = {2023},
  pages     = {245--260},
  isbn      = {978-981-99-7969-1},
}

@inproceedings{kramer2025integrating,
  author       = {Diana Kramer and
                  Lambert Rosique and
                  Ajay Narotam and
                  Elie Bursztein and
                  Patrick Gage Kelley and
                  Kurt Thomas and
                  Allison Woodruff},
  //editor       = {Patrick Gage Kelley and
                  Mainack Mondal and
                  Kami Vaniea},
  title        = {Integrating Large Language Models into Security Incident Response},
  booktitle    = {SOUPS},
  pages        = {133--148},
  publisher    = {{USENIX} Association},
  year         = {2025},
  //url          = {https://www.usenix.org/conference/soups2025/presentation/kramer},
  timestamp    = {Fri, 22 Aug 2025 15:03:50 +0200},
  biburl       = {https://dblp.org/rec/conf/soups/KramerRNBKTW25.bib},
  bibsource    = {dblp computer science bibliography, https://dblp.org}
}

@article{hmimou2025multi,
  author       = {Yasser Hmimou and
                  Mohamed Tabaa and
                  Azeddine Khiat and
                  Zineb Hidila},
  title        = {A Multi-Agent System for Cybersecurity Threat Detection and Correlation
                  Using Large Language Models},
  journal      = {{IEEE} Access},
  volume       = {13},
  pages        = {150199--150215},
  year         = {2025},
  //url          = {https://doi.org/10.1109/ACCESS.2025.3602681},
  //doi          = {10.1109/ACCESS.2025.3602681},
  timestamp    = {Tue, 24 Mar 2026 08:42:14 +0100},
  biburl       = {https://dblp.org/rec/journals/access/HmimouTKH25.bib},
  bibsource    = {dblp computer science bibliography, https://dblp.org}
}

@article{hu2024llm,
  author       = {Yuelin Hu and
                  Futai Zou and
                  Jiajia Han and
                  Xin Sun and
                  Yilei Wang},
  title        = {{LLM-TIKG:} Threat intelligence knowledge graph construction utilizing
                  large language model},
  journal      = {Comput. Secur.},
  volume       = {145},
  pages        = {103999},
  year         = {2024},
  //url          = {https://doi.org/10.1016/j.cose.2024.103999},
  //doi          = {10.1016/J.COSE.2024.103999},
  timestamp    = {Thu, 22 Aug 2024 20:25:15 +0200},
  biburl       = {https://dblp.org/rec/journals/compsec/HuZHSW24.bib},
  bibsource    = {dblp computer science bibliography, https://dblp.org}
}

@inproceedings{alam2024ctibench,
  author       = {Md Tanvirul Alam and
                  Dipkamal Bhusal and
                  Le Nguyen and
                  Nidhi Rastogi},
  //editor       = {Amir Globersons and
                  Lester Mackey and
                  Danielle Belgrave and
                  Angela Fan and
                  Ulrich Paquet and
                  Jakub M. Tomczak and
                  Cheng Zhang},
  title        = {CTIBench: {A} Benchmark for Evaluating LLMs in Cyber Threat Intelligence},
  booktitle    = {NeurIPS},
  year         = {2024},
  //url          = {http://papers.nips.cc/paper\_files/paper/2024/hash/5acd3c628aa1819fbf07c39ef73e7285-Abstract-Datasets\_and\_Benchmarks\_Track.html},
  timestamp    = {Tue, 26 May 2026 17:12:08 +0200},
  biburl       = {https://dblp.org/rec/conf/nips/AlamBNR24.bib},
  bibsource    = {dblp computer science bibliography, https://dblp.org}
}

@inproceedings{bissoli2026benchmarking,
  title = {Benchmarking the effectiveness of multi-agent LLMs in collaborative privacy threat modeling with LINDDUN GO},
  author = {Bissoli, Andrea and Mollaeefar, Majid and Van Landuyt, Dimitri and Ranise, Silvio},
  booktitle = {IWPE},
  year = {2026},
  month = apr
}

@article{liu2024lost,
  author       = {Nelson F. Liu and
                  Kevin Lin and
                  John Hewitt and
                  Ashwin Paranjape and
                  Michele Bevilacqua and
                  Fabio Petroni and
                  Percy Liang},
  title        = {Lost in the Middle: How Language Models Use Long Contexts},
  journal      = {Trans. Assoc. Comput. Linguistics},
  volume       = {12},
  pages        = {157--173},
  year         = {2024},
  //url          = {https://doi.org/10.1162/tacl\_a\_00638},
  //doi          = {10.1162/TACL\_A\_00638},
  timestamp    = {Sat, 15 Nov 2025 13:54:37 +0100},
  biburl       = {https://dblp.org/rec/journals/tacl/LiuLHPBPL24.bib},
  bibsource    = {dblp computer science bibliography, https://dblp.org}
}

@article{tuma2018Threat,
  author       = {Katja Tuma and
                  G{\"{u}}l {\c{C}}alikli and
                  Riccardo Scandariato},
  title        = {Threat analysis of software systems: {A} systematic literature review},
  journal      = {J. Syst. Softw.},
  volume       = {144},
  pages        = {275--294},
  year         = {2018},
  //url          = {https://doi.org/10.1016/j.jss.2018.06.073},
  //doi          = {10.1016/J.JSS.2018.06.073},
  timestamp    = {Sun, 19 Jan 2025 14:04:08 +0100},
  biburl       = {https://dblp.org/rec/journals/jss/TumaCS18.bib},
  bibsource    = {dblp computer science bibliography, https://dblp.org}
}

@article{hamer2025closing,
  author       = {Sivana Hamer and
                  Jacob Bowen and
                  Md. Nazmul Haque and
                  Robert Hines and
                  Chris Madden and
                  Laurie A. Williams},
  title        = {Closing the Chain: How to reduce your risk of being SolarWinds, Log4j,
                  or {XZ} Utils},
  journal      = {CoRR},
  volume       = {abs/2503.12192},
  year         = {2025},
  //url          = {https://doi.org/10.48550/arXiv.2503.12192},
  //doi          = {10.48550/ARXIV.2503.12192},
  eprinttype   = {arXiv},
  eprint       = {2503.12192},
  timestamp    = {Sun, 13 Apr 2025 20:59:20 +0200},
  biburl       = {https://dblp.org/rec/journals/corr/abs-2503-12192.bib},
  bibsource    = {dblp computer science bibliography, https://dblp.org}
}

@inproceedings{DBLP:conf/cscwd/WangHXWJCJ22,
  author       = {Xuren Wang and
                  Songheng He and
                  Zihan Xiong and
                  Xinxin Wei and
                  Zhengwei Jiang and
                  Sihan Chen and
                  Jun Jiang},
  title        = {{APTNER:} {A} Specific Dataset for {NER} Missions in Cyber Threat
                  Intelligence Field},
  booktitle    = {CSCWD},
  pages        = {1233--1238},
  publisher    = {{IEEE}},
  year         = {2022},
  //url          = {https://doi.org/10.1109/CSCWD54268.2022.9776031},
  //doi          = {10.1109/CSCWD54268.2022.9776031},
  timestamp    = {Thu, 02 Jun 2022 16:58:53 +0200},
  biburl       = {https://dblp.org/rec/conf/cscwd/WangHXWJCJ22.bib},
  bibsource    = {dblp computer science bibliography, https://dblp.org}
}

@techreport{cisa2020solarwinds,
  title        = {Emergency Directive 21-01: Mitigate SolarWinds Orion Code Compromise},
  author       = {CISA},
  year         = {2020},
  type         = {Emergency Directive},
  number       = {21-01},
  month        = dec,
  url          = {https://www.cisa.gov/news-events/directives/ed-21-01-mitigate-solarwinds-orion-code-compromise},
  note         = {Accessed: 2026-05-27}
}

@techreport{CommonCriteria2022Part1,
  author      = {{Common Criteria Management Board}},
  title       = {Common Criteria for Information Technology Security Evaluation, Part 1: Introduction and general model},
  institution = {Common Criteria Portal},
  year        = {2022},
  type        = {Standard},
  number      = {CC:2022 Release 1},
  month       = {November},
  //url         = {https://www.commoncriteriaportal.org/files/ccfiles/CC2022PART1R1.pdf},
  note        = {Version 5.1 R1}
}

@misc{baltes2026guidelinesempiricalstudiessoftware,
      title={{Guidelines for Empirical Studies in Software Engineering involving Large Language Models}},
      author={Sebastian Baltes and Florian Angermeir and Chetan Arora and Marvin Muñoz Barón and ...},
      year={2026},
      eprint={2508.15503},
      archivePrefix={arXiv},
      primaryClass={cs.SE},
      url={https://arxiv.org/abs/2508.15503},
}

@article{DBLP:journals/tosem/StolF18,
  author       = {Klaas{-}Jan Stol and
                  Brian Fitzgerald},
  title        = {The {ABC} of Software Engineering Research},
  journal      = {{ACM} Trans. Softw. Eng. Methodol.},
  volume       = {27},
  number       = {3},
  pages        = {11:1--11:51},
  year         = {2018},
  url          = {https://doi.org/10.1145/3241743},
  doi          = {10.1145/3241743},
  bibsource    = {dblp computer science bibliography, https://dblp.org}
}

@standard{ISO42001_2026,
  author       = {{International Organization for Standardization}},
  title        = {Guidance on addressing security threats and vulnerabilities in AI systems},
  number       = {ISO/IEC 27090:2026},
  year         = {2026},
  publisher    = {International Organization for Standardization},
  address      = {Geneva, Switzerland},
  url          = {https://www.iso.org/standard/81230.html}
}

@misc{mitre_attck_2020,
  author       = {{The MITRE Corporation}},
  title        = {{MITRE ATT\&CK{\textregistered}: Design and Philosophy}},
  year         = {2020},
  url          = {https://attack.mitre.org/},
  note         = {Accessed: 2026-10-30}
}

% \appendix

% \section{Styles of lists, enumerations, and descriptions}\label{sec:itemStyles}

%%
\end{document}